# Flagging Invalid Abstracts and Title–Abstract Mismatches in OpenAlex: A Scalable and Reproducible Screening Pipeline

Simon Walo
ETH Zürich
simon.walo@gess.ethz.ch · ORCID: 0000-0003-4251-001X

**Abstract**

Abstracts support large-scale scholarly retrieval and analysis, but text in an abstract field may contain non-abstract material or belong to a different publication. This study develops and evaluates a scalable, multilingual screening pipeline for these distinct problems in OpenAlex. An inclusive abstract-validity definition retains incomplete, noisy, and unconventional descriptions when they convey meaningful publication-related information. LLM-generated weak labels for 20,000 records are used to fine-tune an mmBERT-base validity classifier. A separate title–abstract workflow combines multilingual embedding similarity with LLM mismatch judgments, using similarity thresholds to control LLM processing volume. Independent, blinded single-annotator evaluation comprises a 300-record random validity test, 100 targeted diagnostic cases, and a 470-record stratified mismatch sample representing 18,770 pairs that passed validity screening. On the random test, the classifier detects invalid abstracts with a precision of 0.818, a recall of 0.900, and an F1 score of 0.857; 288 of 290 reference-valid records are retained. Targeted diagnostic F1 is 0.733. Weighted all-pairs mismatch precision, recall, and F1 are 0.814, 0.663, and 0.731. A similarity cutoff below 0.55 routes only 6.7% of pairs to Qwen while retaining 56 of its 57 human-confirmed mismatch flags, with estimated human-reference recall of 0.651. These recall estimates remain sensitive to unobserved errors in sparsely annotated high-similarity records. Small rare-class samples and single-annotator judgments further limit inference. The framework provides adaptable screening rules and auditable outputs for human review or application-specific filtering, rather than definitive assessments of abstract usability or bibliographic correctness.

## 1. Introduction

Abstracts provide compact representations of scholarly publications and support large-scale applications such as literature retrieval, topic modeling, document classification, bibliometric analysis, and semi-automated evidence screening. The reliability of these applications depends partly on whether records contain genuine abstract-like information and whether an abstract is associated with the correct publication (see, e.g., Spiero et al. 2025). Non-abstract text can introduce irrelevant vocabulary and misleading signals, while an abstract paired with an unrelated title can cause a publication to be retrieved, classified, or analyzed under the wrong subject.

These problems are related but conceptually distinct. A text may be a coherent and informative scientific abstract yet belong to a different publication. Conversely, text may concern the correct publication but consist primarily of bibliographic metadata, interface text, or another form of non-abstract content. This study therefore separates two screening tasks: *abstract validity*, which asks whether a text can reasonably be treated as an abstract or abstract-like description of a publication, and *title–abstract consistency*, which asks whether a title and abstract could reasonably belong to the same publication.

OpenAlex provides open infrastructure for large-scale bibliometric research, making scholarly metadata and abstracts available for computational analysis (Priem et al. 2022). Its usefulness, however, depends on the quality of the underlying records. Previous research has documented limitations in metadata completeness, accuracy, and coverage, including problems with publication types, language fields, geographic representation, retraction metadata, and abstract availability (Delgado-Quirós and Ortega 2024; Alonso-Álvarez and van Eck 2025; Céspedes et al. 2025; Doğan and Sezen 2026; Haupka 2026; Hauschke and Nazarovets 2026; Culbert et al. 2025). More directly, Kim, Holst, and Ginis (2026) identify heterogeneous integrity problems in OpenAlex abstracts, ranging from insufficient content and truncation to placeholders, bibliographic metadata, and web-scraping artefacts. These findings show that the presence of text in an abstract field does not establish that it contains meaningful publication information or belongs to the accompanying title.

While this literature establishes the need for quality assessment, a methodological gap remains between documenting metadata problems and providing adaptable tools for screening them at scale. The present study addresses this gap by developing a reproducible framework that distinguishes two tasks: identifying clearly non-abstract content and detecting title–abstract mismatches. It adopts an inclusive definition of abstract validity, retaining incomplete, noisy, or unconventional text when it conveys meaningful publication-related information, while assessing title–abstract consistency separately. It therefore asks:

*How can a scalable, multilingual pipeline identify clearly non-abstract content and title–abstract mismatches in OpenAlex, and what screening performance and processing trade-offs does it achieve?*

To address this question, the study develops and evaluates two complementary screening approaches. First, it uses LLM-generated weak labels to train a multilingual mmBERT-base classifier that identifies clearly non-abstract content. Second, it assesses title–abstract consistency through a two-stage workflow: a multilingual embedding model computes cosine similarity for every eligible pair, and pairs below a selected threshold are passed to a generative LLM for a binary mismatch judgment. This design combines comparatively fast screening across large collections with more computationally intensive judgments for a smaller subset, while allowing researchers to adjust the processing workload through the similarity threshold. Performance is assessed against independent human reference labels, using representative and targeted samples for abstract validity and a weighted stratified sample for title–abstract mismatch.

The study makes three main contributions. First, it translates abstract-quality concerns into two explicit screening tasks with inclusive decision rules, distinguishing clearly non-abstract content from text that is usable but potentially attached to the wrong title. Second, it provides a scalable, multilingual screening framework whose prompts, models, thresholds, and review criteria can be adapted to different research purposes. Third, it demonstrates an evaluation strategy for rare metadata problems that distinguishes agreement with weak labels from independent human-reference performance and separates representative estimation from targeted diagnosis. Together, these contributions provide a methodological basis for moving from descriptions of metadata defects to systematic, review-oriented screening, supported by the release of code, model artifacts, prompts, and evaluation procedures.

Its predictions are not definitive assessments of usability or bibliographic correctness, and neither embedding similarity nor the classifier score is treated as a calibrated probability of correctness. Users can adapt the task definitions, prompts, models, and thresholds to their research needs, with independent validation of modified decision rules. Its practical value lies in making large collections easier to screen while keeping decisions transparent, auditable, and reversible.

# 2. Related work

## 2.1 OpenAlex metadata quality and abstract integrity

OpenAlex provides open infrastructure for bibliometric research and broad access to scholarly metadata (Priem et al. 2022). Subsequent studies have documented variation in the quality, completeness, and coverage of its publication-type and language fields, geographic representation, retraction metadata, journal-publication classification, and abstract availability (Delgado-Quirós and Ortega 2024; Alonso-Álvarez and van Eck 2025; Céspedes et al. 2025; Doğan and Sezen 2026; Haupka 2026; Hauschke and Nazarovets 2026; Culbert et al. 2025). These findings establish that OpenAlex metadata quality is multidimensional: the presence of an abstract does not establish that the text is complete, abstract-like, or associated with the correct publication.

Kim, Holst, and Ginis (2026) provide the closest direct precedent to the present study by identifying seven categories of integrity problems in approximately 10,000 English-language OpenAlex journal abstracts: insufficient content, bibliographic or repository metadata, text from the wrong document section, web-scraping artefacts, truncation, missing-abstract placeholders, and text from an inappropriate scholarly genre. Their taxonomy highlights the heterogeneity of abstract-integrity problems, but not all such problems render a record unusable for every analytical purpose. The present study therefore adopts a narrower, intentionally inclusive binary validity target: incomplete, noisy, truncated, unconventional, or poorly structured text remains valid when it conveys meaningful publication-related information. Placeholders and pure metadata map most directly to invalidity, alongside unrelated interface text, unreadable material, and other content without meaningful publication-related information. Other categories, including wrong-section text and unconventional scholarly genres, require content-sensitive judgments rather than automatic classification as invalid. Title–abstract mismatch is assessed separately because even a coherent and informative abstract may be attached to the wrong publication title.

The present study also differs in purpose from work that estimates abstract availability or the prevalence of integrity problems. It conditions on records with nonempty titles and abstracts and therefore does not estimate missingness. Instead, it operationalizes a screening rule that flags only clearly non-abstract content. Title–abstract mismatch is treated as a separate problem because valid abstract-like text may still belong to another publication.

## 2.2 Automated scientific-text similarity and consistency analysis

Prior research has used TF-IDF, cosine similarity, and learned document representations to compare scientific texts and assess their semantic consistency (Gómez and Vázquez 2022; Mysore et al. 2022; Umar et al. 2024). These approaches motivate the use of embeddings to rank title–abstract pairs by semantic proximity. However, semantic similarity and bibliographic correctness are not equivalent: an unrelated pair may share disciplinary vocabulary, while a legitimate pair may have low similarity because the title is broad, the abstract is narrow, the wording is multilingual, or the text is short or noisy.

Cosine similarity should consequently be interpreted as a model- and context-dependent ranking signal rather than as a calibrated probability that two texts belong together. Its distribution depends on the embedding model, prompting or retrieval instructions, domains, languages, and text lengths (Steck et al. 2024). In the proposed screening workflow, similarity is computed for the full eligible dataset and a chosen threshold defines which records proceed to the separate binary LLM mismatch judgment. The threshold is therefore an operational allocation rule, not the mismatch decision itself.

## 2.3 LLM-assisted annotation and weak supervision

Large language models can generate annotations at a scale that supports weakly supervised learning, reducing the amount of manual labeling required for model development (Tekumalla and Banda 2023). Qwen3.6 supports 201 languages (Qwen Team 2026), which makes the labeling stage suitable for a multilingual collection, although language coverage does not guarantee equal annotation quality across languages. Generated labels may also contain systematic errors that propagate into a student classifier (Sun and Liu 2026). Evaluation against labels produced by the same LLM process therefore measures agreement with that labeling process, not independent validity.

This distinction is especially important in the present pipeline, which contains three different forms of output: Qwen-generated weak labels used to train the abstract-validity classifier, predictions from the resulting mmBERT-base classifier, and separate Qwen judgments of title–abstract mismatch. Independent human reference labels are used to evaluate the final screening outputs. The study accordingly reports weak-label validation separately from performance on the representative random validity test, targeted validity diagnostics, and the stratified mismatch evaluation.

### 2.4 Positioning of the present study

The study complements prevalence-oriented research by focusing on operational screening and evaluation under severe class imbalance. The main contribution is therefore not a new estimate of how often OpenAlex records contain integrity problems. It is a reproducible framework that separates two data-quality tasks, distinguishes weak labels from independent evaluation, combines representative and targeted assessment, and provides outputs that can inform human review or automated filtering.

## 3. Data and task definitions

### 3.1 Data source and eligibility criteria

The study uses article records obtained from the OpenAlex /works endpoint with sample=10000 and the filters has_abstract:true and type:article. No language restriction is applied. The requested fields include the OpenAlex identifier, DOI, title, display name, publication year, language, work type, primary topic, and abstract inverted index. Because the endpoint is not version-pinned, the sampled records represent the state of OpenAlex returned during collection rather than a permanently fixed database snapshot.

Abstract text is reconstructed from the inverted index by associating each word with its recorded positions, ordering the resulting word–position pairs, and joining the words with spaces. Records are eligible only when both the title and reconstructed abstract are present and nonempty.

The retained analytical fields are the OpenAlex ID, DOI, title, reconstructed abstract, publication year, language, and available topic hierarchy. Language is taken directly from the OpenAlex language field, and scientific domain is derived from the available top-level OpenAlex domain assignment. Missing domain assignments are retained as a separate category.

### 3.2 Sampling, dataset construction, and analytical roles

Records were downloaded on November 16, 2026, using the initial random-sampling seed 20261116. For each seed, the downloader requests up to 100 pages of 100 records and can continue through as many as 100 consecutive seeds until the required datasets are filled. Among eligible records encountered in sampling order, the first 300 are reserved for the random validity test, the next 2,000 form the diagnostic candidate pool, and subsequent records fill the validity training set to 20,000. The completed training set is then shuffled using the same seed.

OpenAlex IDs are deduplicated globally across requested pages and seeds before title and abstract eligibility checks. Separation between the reserved groups is additionally assessed using normalized DOIs, normalized abstract token sequences, and near-duplicate candidates that share five-word shingles. Candidate near-duplicates are confirmed with a 0.95 SequenceMatcher similarity threshold. These checks reduce obvious cross-group overlap but are heuristic: except for repeated OpenAlex IDs, records are not deduplicated against other records within the same group, and the procedure does not establish independence from earlier experiments or from the pretraining data of the models used.

**Table 1.** Dataset sizes, selection, label sources, and analytical roles.

| Dataset or split | Size | Selection | Label or signal | Role |
| --- | --- | --- | --- | --- |
| **Abstract-validity datasets** | | | | |
| Validity training set | 20,000 | Final eligible training dataset assembled after reserved groups and overlap checks. | Qwen weak labels | Provide the complete dataset divided into the training and validation partitions below. |
| Validity training partition | 18,000 | Stratified 90% partition of the 20,000-record weakly labeled training set. | Qwen weak labels | Fit the mmBERT-base validity classifier. |
| Weak-label validation partition | 2,000 | Stratified 10% partition of the weakly labeled training set. | Qwen weak labels | Select the checkpoint using invalid-class F1; measures agreement with weak labels. |
| Random validity test | 300 | First eligible records reserved before model training. | Blinded single-author human labels | Estimate classifier performance for the sampled eligible population. |
| Diagnostic candidate pool | 2,000 | Eligible records reserved after the random test and scored after training. | Classifier predictions and scores | Source pool for targeted diagnostics. |
| Targeted validity diagnostic set | 100 | 50 predicted-invalid records and 50 predicted-valid records nearest 0.5. | Blinded single-author human labels | Investigate flagged and near-boundary cases; not estimate prevalence. |
| **Title–abstract mismatch datasets** | | | | |
| Mismatch analyzed population | 18,770 | Records from the 20,000-record validity training set classified as valid by the trained classifier. | Embedding similarity and Qwen mismatch labels | Define the finite population for mismatch screening and evaluation. |
| Stratified mismatch evaluation sample | 470 | All 70 Qwen-predicted mismatches plus 100 predicted matches from each of four similarity bands. | Blinded single-author human labels | Weighted evaluation with stratified bootstrap uncertainty. |

After the abstract-validity classifier is trained, the 2,000 diagnostic candidates are scored. The targeted diagnostic set contains 50 randomly selected records predicted to be invalid and 50 predicted-valid records closest to the 0.5 decision threshold. This selection deliberately concentrates difficult and flagged cases and is not representative of the sampled OpenAlex population.

The title–abstract pipeline is applied to the 20,000-record validity training set after abstract-validity classification. Of these records, 18,770 are classified as valid and enter the title–abstract analysis; the remaining 1,230 are classified as invalid and excluded from this stage. All records already satisfy the nonempty-title and nonempty-abstract eligibility criteria. The publicly released tools also support independent use, but that configuration was not evaluated in the present analysis.

Table 1 summarizes dataset sizes, selection procedures, label sources, and analytical roles.

## 3.3 Classification targets

**Abstract validity.** Label 1 indicates that the text can reasonably be treated as an abstract or abstract-like description of a publication. Incomplete, noisy, truncated, unconventional, or poorly structured text remains valid when it conveys meaningful publication-related information. Label 0 is reserved for clearly non-abstract content, including unreadable or nonsensical text, pure bibliographic or repository metadata, placeholders, unrelated interface text, and other material without meaningful publication-related information. The full abstract-validity labeling prompt is reproduced in Appendix A.1.

**Title–abstract consistency.** Label 1 indicates that the title and abstract could reasonably belong to the same publication, including cases with broad topical overlap or differences in wording, emphasis, or specificity. Label 0 indicates that the title and abstract are clearly unrelated. The full title–abstract mismatch prompt is reproduced in Appendix A.2.

Both targets concern textual function and topical consistency. They do not assess scientific quality, factual accuracy, research integrity, or whether a publication should be included in a downstream analysis. Ambiguous cases default to the inclusive label, and automated outputs can inform human review or application-specific filtering decisions.

## 3.4 Language and scientific-domain composition

The 20,000-record validity training set is predominantly English (75.2%) but includes records in many other languages. Its largest domain groups are Social Sciences (34.5%), Physical Sciences (30.6%), Health Sciences (21.8%), and Life Sciences (12.4%); 0.7% lack a top-level domain assignment. The 300-record random validity test has a broadly similar language profile, with 77.0% English, and spans the same four domain groups. This multilingual composition motivates the use of Qwen3.6 (201 supported languages; Qwen Team 2026), Qwen3-Embedding-4B (more than 100; Zhang et al. 2025), and mmBERT (1,833 languages represented in its decay-phase training; Marone et al. 2025), rather than an English-only screening stack.

The targeted validity diagnostic set differs substantially because it is selected using model predictions and decision-boundary proximity. English accounts for 56.0% and Chinese for 18.0%; Social Sciences account for 59.0%. These distributions describe the selected diagnostic cases and must not be interpreted as population estimates.

Among the 18,770 records entering the mismatch analysis, 76.3% are English, and the population is distributed across Social Sciences (33.0%), Physical Sciences (31.8%), Health Sciences (22.4%), and Life Sciences (12.8%). The unweighted 470-record mismatch evaluation sample contains larger non-English and Social Sciences shares because of deliberate enrichment across prediction and similarity strata. Weighted performance estimates target the analyzed population rather than the raw composition of this sample.

Complete language and domain counts are reported in Appendix A.3. The available evaluation samples are generally too small for reliable performance estimates for most individual languages or domains; subgroup results should therefore be treated as exploratory where reported.

# 4. Methods

The screening pipeline contains two related but distinct branches. The abstract-validity branch uses LLM-generated weak labels to fine-tune a multilingual classifier. The title–abstract branch computes embedding similarity for every analyzed pair and uses a selected similarity threshold to determine which pairs proceed to a separate LLM mismatch judgment. The embedding threshold controls processing volume; it is not itself the final mismatch decision.

## 4.1 Weak-label generation for abstract validity

Qwen3.6-35B-A3B-FP8 (Qwen Team 2026), which supports 201 languages, generates binary labels for the 20,000 training abstracts using the inclusive validity definition in Section 3.3 and the full prompt in Appendix A.1. Its broad stated language coverage makes it suitable for labeling the multilingual training set, although coverage alone does not establish equal annotation quality across languages.

All Qwen3.6 annotation jobs use thinking mode with temperature 1.0, top-p 0.95, top-k 20, min-p 0.0, presence penalty 1.5, and repetition penalty 1.0. A response is accepted only when it contains the </think> separator and the trimmed final answer is exactly 0 or 1. The validator retries an unusable response once. If the second attempt remains unusable, it records -1 and issues a warning; the sampling notebook subsequently requires all labels to be binary and stops rather than silently dropping such records.

The generated labels are weak supervision rather than independent reference labels. Their held-out validation performance indicates how well the student classifier reproduces the Qwen labeling process, whereas the human-labeled evaluations described in Section 5 assess agreement with an independent operational reference.

## 4.2 Abstract-validity classifier

The classifier fine-tunes jhu-clsp/mmBERT-base, a multilingual encoder based on the ModernBERT architecture. The base model has 307 million parameters in total, including 110 million non-embedding parameters, with 22 layers, hidden size 768, 12 attention heads, a 256,000-token vocabulary, and a maximum sequence length of 8,192 tokens (Marone et al. 2025).

mmBERT-base was selected for multilingual screening. Its documentation describes training on more than 3 trillion tokens spanning more than 1,800 languages, with 1,833 languages represented during the decay phase and a training design intended to support low-resource-language representation and cross-lingual transfer (Marone et al. 2025). This breadth is relevant because the OpenAlex samples contain many languages, although broad pretraining coverage does not establish equal downstream performance across them.

The 20,000 weakly labeled records are divided with a stratified 90/10 split into 18,000 training records and 2,000 validation records. Fine-tuning uses a maximum sequence length of 8,192 tokens, three epochs, learning rate $4 \times 10^{-5}$, batch size four, and 16 gradient-accumulation steps. Weighted cross-entropy addresses class imbalance. The checkpoint with the highest invalid-class F1 on the weak-label validation partition is retained.

At inference, the model outputs a validity score and label while retaining the record identifier and original input columns. Scores greater than 0.5 are classified as valid; scores at or below 0.5 are classified as invalid. The threshold is fixed before examination of the random human-labeled test set.

### 4.3 Title–abstract embedding similarity

Qwen3-Embedding-4B embeds every eligible title and abstract in the 18,770-record analyzed population. The model supports more than 100 languages (Zhang et al. 2025). Each title is paired with the following retrieval instruction: *“Given the title of a scientific publication, retrieve corresponding abstracts that match the title.”* The abstract is embedded as the candidate document.

Title and abstract embeddings are L2-normalized. The dot product of each paired embedding then gives cosine similarity. Lower similarity concentrates potentially inconsistent pairs, but similarity is not interpreted as a calibrated probability or as proof of mismatch.

Threshold selection should therefore balance the fraction of records requiring LLM processing against human-reference precision and recall and the concentration of Qwen mismatch flags. Any operational threshold must be selected and validated for the specific embedding model, retrieval instruction, language and domain composition, and title and abstract length distribution; the candidate thresholds examined here should not be assumed to transfer unchanged to another collection.

### 4.4 Qwen title–abstract mismatch judgments

For selected title–abstract pairs, Qwen3.6-35B-A3B-FP8 applies the inclusive consistency prompt in Appendix A.2. The same thinking-mode decoding configuration and output-validation procedure used for weak-label generation are applied here.

In the completed analysis, Qwen judgments were generated for all 18,770 pairs to permit evaluation across the full similarity distribution and to construct the threshold trade-off. For deployment, the publicly released implementation supports applying Qwen only to pairs below a chosen threshold.

### 4.5 Computational implementation and runtime

Annotation, training, embedding, and inference jobs were run on the Arrhenius Cluster through the National Academic Infrastructure for Supercomputing in Sweden (NAISS). Each job used one NVIDIA GH200 module with 96 GB of HBM and 128 GB of LPDDR memory. The aarch64 container environment included vLLM 0.32.0, Transformers 5.19.0, Accelerate 1.15.0, Datasets 5.2.0, scikit-learn 1.9.1, pandas 3.1.1, PyArrow 26.0.1, NumPy 2.2.6, huggingface_hub 2.2.0, and FAISS 1.14.1.

Measured wall-clock runtimes on the specified single-GH200 jobs were 23.13 minutes for generating 20,000 Qwen validity labels, 14 minutes 15 seconds for fine-tuning mmBERT-base, and 0.64 minutes for mmBERT inference over the 300-record random test, 2,000 diagnostic candidates, and 20,000-record dataset. Producing embeddings and cosine similarities for 18,770 title–abstract pairs took 2 minutes, while generating Qwen mismatch judgments for all 18,770 pairs took 27.74 minutes.

These measurements motivate the staged deployment design. Fast classifier inference and embedding computation can be applied across a large collection, while the similarity threshold controls the volume passed to the slower LLM mismatch stage. Runtime comparisons describe the specified hardware and software environment and should not be interpreted as hardware-independent benchmarks.

## 5. Evaluation design

The evaluation separates representative performance estimation from targeted diagnosis. The random validity test estimates classifier performance for the sampled eligible OpenAlex population, whereas the targeted validity set deliberately concentrates flagged and near-boundary cases. The mismatch evaluation uses stratified sampling and analysis weights to estimate performance for the finite population of 18,770 analyzed title–abstract pairs.

### 5.1 Human annotation protocol

A single annotator (the author) assigned all human reference labels using the inclusive task definitions in Section 3.3 and the corresponding prompt guidelines. The annotator did not have access to classifier predictions, Qwen mismatch judgments, validity scores, embedding similarities, sampling strata, or other model outputs. Model outputs and sampling information were retained in separate keys rather than exposed in the annotation workbooks. For the mismatch task, the annotation workbook contained only a separate evaluation identifier, title, abstract, and gold-label column; Qwen labels, similarities, OpenAlex identifiers, and sampling information were held in the separate key.

For records in languages the annotator did not understand, titles and abstracts were translated with Google Translate before labeling. This procedure supports pooled multilingual evaluation but does not independently validate translation quality or language-specific model performance. The labels should therefore be interpreted as single-annotator operational reference judgments rather than a consensus gold standard.

Ambiguous cases followed the inclusive rule. Partly available, short, noisy, or unconventional text was accepted unless the evidence clearly supported an invalid or mismatched label. For title–abstract consistency, a pair was labeled as a match when the texts could reasonably belong together, even if the abstract itself would fail the separate validity criterion. When it was unclear whether a title and abstract could belong to the same publication, the annotator searched online for the original publication and checked its title and abstract. If the original publication was unavailable, the pair defaulted to a match.

## 5.2 Abstract-validity evaluation

**Representative random test.** The 300-record random test was reserved before classifier training and is used to estimate performance for sampled OpenAlex article records with nonempty titles and reconstructed abstracts. The classifier, checkpoint, and 0.5 decision threshold were fixed before the human labels for this test were examined.

**Targeted diagnostic set.** The diagnostic set was selected from the reserved candidate pool as described in Section 3.2. This design enriches the sample for flagged and difficult cases; its class distribution, accuracy, and error rate are not estimates for the sampled OpenAlex population.

The notebook combines both validity groups in a shuffled annotation workbook without model predictions or scores and evaluates them separately after labels are entered. All 400 rows received human labels; no unlabeled evaluation rows were excluded.

For each validity sample, the analysis reports the confusion matrix, accuracy, precision and recall for the invalid class, class-specific F1 scores, and macro F1. Invalid is treated as the positive class when confusion entries are presented as TP / FN / FP / TN. Because invalid records are rare in the random test, class-specific metrics and uncertainty are emphasized rather than accuracy alone.

Confidence intervals are estimated separately for the random validity test and targeted diagnostic set using 2,000 paired nonparametric bootstrap replicates. Within each set, records are sampled with replacement to the original sample size, retaining each human reference label and model prediction as a pair. Accuracy, invalid-class F1, valid-class F1, and macro F1 are recalculated in each replicate; the empirical 2.5th and 97.5th percentiles define the 95% confidence intervals. The random-number generator is initialized once with seed 42, and the same random-number stream is used for both analyses. Undefined F1 values are assigned zero. Intervals for the targeted diagnostic set describe uncertainty conditional on its intentionally enriched composition, not population-level performance.

Language- and domain-specific analyses are reported only where counts permit. Any post hoc subgroup results are identified as exploratory and must be distinguished explicitly from prespecified confirmatory analyses; most available subgroups are too small for stable estimates.

## 5.3 Title–abstract mismatch evaluation

The mismatch evaluation assesses Qwen’s binary mismatch judgments against the human annotations. Prompt refinement used a separate random sample of 300 records. No prompt-refinement record was included in the final evaluation sample.

Sampling cells were defined jointly by Qwen prediction and embedding-similarity band. All 70 Qwen-predicted mismatches were included as a census. From Qwen-predicted matches, 100 records were sampled from each of four similarity bands: <0.35, 0.35–<0.45, 0.45–0.55, and >0.55–1.00. The realized sample therefore contains 470 records, all with blinded binary human labels; class 0 denotes a mismatch and class 1 a match.

For Qwen-predicted matches, the four joint cells had population and annotated-sample sizes of 220/100, 278/100, 696/100, and 17,506/100. Their analysis weights were consequently 2.20, 2.78, 6.96, and 175.06. Each of the 70 census records received weight 1. For record $i$ in cell $h$, the weight is $w_i = N_h/n_h$, where $N_h$ is the cell population and $n_h$ is its realized annotated sample size.

For similarity-stratified summaries and bootstrap resampling, the mismatch census is distributed across the four similarity bands as 54, 9, 5, and 2 records. Combining these census records with the predicted-match populations produces band totals of 274, 287, 701, and 17,508, which sum to the 18,770-record finite evaluation population. No analyzed record had a missing or out-of-range similarity.

The weighted evaluation estimates screening performance for the 18,770 analyzed title–abstract pairs rather than giving equal weight to each sampling cell. Because these pairs originate from random sampling of OpenAlex records, the findings also provide evidence about expected performance on the broader population represented by that sampling process, subject to the study’s eligibility criteria and upstream validity filtering. Generalization beyond the analyzed collection remains subject to sampling uncertainty and potential differences in record composition; the results should not be interpreted as estimates for all OpenAlex works. Weighted accuracy is the estimated proportion of analyzed records classified correctly. Mismatch-class F1 and match-class F1 are calculated separately from the weighted confusion counts. Macro F1 is the unweighted mean of the two class-specific F1 scores. Weighted confusion counts are sums of record weights and may be non-integer. All performance metrics are calculated using unrounded weighted confusion counts. The primary aim is to evaluate Qwen’s mismatch judgments, not to estimate mismatch prevalence across OpenAlex.

Uncertainty is estimated with 2,000 stratified bootstrap replicates initialized with seed 42. Each replicate resamples with replacement within every non-census joint cell while retaining that cell’s observed sample size; census cells remain fixed. Metrics are recalculated with the analysis weights, and the 2.5th and 97.5th percentiles of the replicate distribution define the 95% confidence intervals. If no missed mismatches are observed in a non-census cell, these replicates contribute zero misses from that cell and do not capture uncertainty about errors among its unannotated records.

## 5.4 Evaluation of the two-stage screening rule

The same independent human annotations are used to evaluate both embedding similarity and Qwen mismatch judgments as complementary signals. The deployed two-stage rule is evaluated at cosine-similarity thresholds of 0.35, 0.45, and 0.55, together with an all-pairs reference scenario. At threshold t, pairs with similarity below t are sent to Qwen and receive its binary judgment; pairs at or above t are not processed and are provisionally classified as matches. Mismatch is treated as the positive class. For each threshold, exact workload is calculated from all 18,770 analyzed pairs, while human-reference true positives, false positives, false negatives, true negatives, precision, recall, F1, and accuracy are estimated with the record-level analysis weights.

False negatives are separated into mismatches that Qwen misses among processed pairs and mismatches excluded at or above the similarity threshold. The share of Qwen true-positive flags retained is reported separately from human-reference recall: the former uses the all-pairs Qwen true positives as its denominator, whereas recall uses all weighted human-reference mismatches. Uncertainty for the human-reference metrics is estimated with the stratified bootstrap described in Section 5.3. Workload and Qwen-label yield are observed descriptive quantities for the complete analyzed population and therefore receive no sampling intervals. Thresholds use a strict similarity $< t$ rule; no analyzed record was exactly equal to 0.35, 0.45, or 0.55.

### 5.5 Qualitative error analysis

Qualitative review examines all false-invalid and false-valid predictions from both abstract-validity evaluation groups and all missed and false mismatch judgments identified in the stratified mismatch evaluation sample. Cases are examined by textual function, genre, language, brevity, corruption, and the directness of the title–abstract relationship.

The review covers all observed errors in the evaluated samples, but these samples have different selection designs and analytical roles. The error tables therefore provide a complete account of observed evaluation errors, not representative estimates of the frequency of particular failure mechanisms in the broader population. Observed patterns are treated as hypotheses for a future coded error taxonomy.

## 6. Results

### 6.1 Abstract-validity performance

**Weak-label validation during mmBERT training.** When mmBERT-base was fine-tuned on the Qwen-generated abstract-validity annotations, its predictions on the held-out Qwen-annotated validation partition achieved invalid-class precision of 0.906, recall of 0.862, and F1 of 0.883. These values measure how well mmBERT reproduces the Qwen annotations; they are not estimates of independent human-reference performance.

**Representative random test.** The 300 human-labeled records contain 10 invalid and 290 valid cases. The classifier identifies nine invalid records, misses one invalid record, incorrectly flags two valid records, and correctly classifies 288 valid records. The resulting invalid-class precision is 0.818, recall 0.900, and F1 0.857 (95% bootstrap CI 0.667–1.000). Accuracy is 0.990 (95% CI 0.977–1.000), valid-class F1 is 0.995 (95% CI 0.988–1.000), and macro F1 is 0.926 (95% CI 0.827–1.000). Of the 290 reference-valid abstracts, 288 are retained, giving valid-class recall of 0.993 and a false-invalid rate of 0.69%.

The random-test results indicate high agreement for the sampled eligible population, but the invalid-class estimates are based on only 10 reference-invalid records. Consequently, one or two errors materially change invalid-class precision, recall, and F1, as reflected in the wide confidence interval.

**Targeted diagnostics.** Among the 100 deliberately selected records, the human labels contain 51 invalid and 49 valid cases. The classifier identifies 37 invalid records, misses 14 invalid records, incorrectly flags 13 valid records, and correctly classifies 36 valid records. Invalid-class precision is 0.740 and recall is 0.725. Accuracy is 0.730 (95% CI 0.650–0.810), invalid-

class F1 is 0.733 (95% CI 0.632–0.821), valid-class F1 is 0.727 (95% CI 0.620–0.819), and macro F1 is 0.730 (95% CI 0.644–0.810).

The lower diagnostic performance describes an intentionally difficult mixture of predicted-invalid and near-threshold records. It should not be interpreted as the classifier’s expected population error rate or as an estimate of invalid-record prevalence.

**Table 2.** Abstract-validity classifier performance by evaluation dataset.

| Measure | Random validity test (n = 300) | Targeted diagnostics (n = 100) |
| --- | --- | --- |
| Invalid-class F1 | 0.857 (0.667–1.000) | 0.733 (0.632–0.821) |
| Invalid-class precision | 0.818 | 0.740 |
| Invalid-class recall | 0.900 | 0.725 |
| Valid-class F1 | 0.995 (0.988–1.000) | 0.727 (0.620–0.819) |
| Macro F1 | 0.926 (0.827–1.000) | 0.730 (0.644–0.810) |
| Accuracy | 0.990 (0.977–1.000) | 0.730 (0.650–0.810) |
| True invalid flags | 9 | 37 |
| Missed invalid records | 1 | 14 |
| False invalid flags | 2 | 13 |
| Correctly classified valid records | 288 | 36 |

**Notes:** Parentheses show 95% bootstrap confidence intervals where reported. The targeted diagnostic set is not representative of the sampled population.

## 6.2 Abstract-validity error patterns

All observed abstract-validity classification errors from the random test and targeted diagnostic set were reviewed. Appendix A.4 provides the complete inventory of 30 errors: three from the random test and 27 from the targeted diagnostic set, consistent with Section 6.1. The inventory distinguishes false-invalid flags (valid records predicted invalid) from false-valid predictions (invalid records predicted valid). With invalid treated as the positive class, these correspond to false positives and false negatives, respectively.

False-invalid flags span short notices, issue summaries, publication-series descriptions, editorial and news-like material, archival descriptions, multilingual reporting, and other unconventional descriptions. Examples include an issue summary for Wisconsin magazine of history, a brief personnel-management notice, a description of the Minor Planet Electronic Circulars, and an archival description of correspondence. These cases suggest difficulty recognizing publication-related information outside conventional abstract form.

False-valid predictions include a no-abstract placeholder, a duplicated title, a bibliographic fragment, acknowledgements, journal-level boilerplate, a symposium program, affiliation-like material, and primary-text or narrative excerpts. Coherent or topical language can therefore be accepted even when it does not function as an abstract-like description of the particular publication.

The contrast between an archival description of correspondence labeled valid and a historical letter excerpt labeled invalid illustrates the importance of textual function rather than genre alone. These errors suggest testing whether adding more unconventional but valid descriptions and more examples of clearly non-abstract material to the training set improves classification. Reducing false-invalid flags would improve invalid-class precision, whereas reducing false-valid predictions would improve invalid-class recall. These interpretations cover all supplied evaluation errors, not a selected subset, but the evaluation samples are limited and differently selected. Without systematic coding and appropriate treatment of the sampling designs, the patterns remain qualitative hypotheses rather than population-level estimates of failure-mechanism frequency.

### 6.3 Title–abstract mismatch performance

Qwen labels 70 of 18,770 analyzed title–abstract pairs as mismatches, corresponding to approximately 0.37%. This is a model-label rate, not an independently established mismatch prevalence.

All 470 sampled records received human annotations, and the weighted analysis represents the full 18,770-record finite population through the sampled cells. Weighted accuracy is 0.998 (95% stratified bootstrap CI 0.997–0.999), mismatch-class F1 is 0.731 (95% CI 0.646–0.813), and match-class F1 is 0.999 (95% CI 0.998–0.999). Here, full population representation means that the annotated sampling cells cover the entire analyzed population through weighting; it does not mean that all 18,770 records were manually annotated. The weighted estimates assume that the annotated records are representative within each sampling cell.

The weighted confusion matrix contains 57 true mismatch flags, 29 missed mismatches, 13 false mismatch flags, and 18,671 correctly predicted matches. These counts sum to the 18,770-record analyzed population. The very high overall accuracy is driven by the rarity of mismatches and should therefore be interpreted together with mismatch-class F1 and the weighted confusion counts.

Table 3 reports Qwen’s mismatch-detection performance separately within each similarity band. Each similarity-band column evaluates Qwen’s judgments only for pairs in that band. The table does not apply a similarity cutoff or provisionally classify any unprocessed pairs as matches. Mismatch-class F1 is 0.733 below 0.35, 0.941 at 0.35–<0.45, 0.501 at 0.45–0.55, and 0.667 above 0.55. These weighted point estimates should be interpreted alongside the number of observed mismatches. No false negatives were observed in the sampled predicted-match records in the 0.35–<0.45 and >0.55 bands, but this does not establish that no mismatches exist among unsampled predicted matches. In particular, the highest-similarity band contains only one human-confirmed mismatch among annotated records. An ordinary within-cell bootstrap cannot capture uncertainty about errors absent from the observed sample. To show how unobserved mismatches in this highest-similarity cell could affect overall recall, Table A5 (Appendix A.6) varies their assumed number while holding estimates for the other cells fixed.

**Table 3.** Qwen title–abstract mismatch performance by similarity band and overall for the 18,770 analyzed pairs.

| Measure | <0.35 | 0.35–<0.45 | 0.45–0.55 | >0.55–1.00 | Overall (weighted) |
| --- | --- | --- | --- | --- | --- |
| Population N | 274 | 287 | 701 | 17,508 | 18,770 |
| Annotated n | 154 | 109 | 105 | 102 | 470 |
| TP / FN / FP / TN | 44 / 22 / 10 / 198 | 8 / 0 / 1 / 278 | 4 / 7 / 1 / 689 | 1 / 0 / 1 / 17,506 | 57 / 29 / 13 / 18,671 |
| Precision | 0.815 | 0.889 | 0.800 | 0.500 | 0.814 |
| Recall (95% CI) | 0.667 (0.556–0.800) | 1.000 (—) | 0.365 (0.161–1.000) | 1.000 (—) | 0.663 (0.535–0.812) |
| Mismatch-class F1 (95% CI) | 0.733 (0.661–0.807) | 0.941 (—) | 0.501 (0.268–0.889) | 0.667 (—) | 0.731 (0.646–0.813) |
| Match-class F1 (95% CI) | 0.925 (0.891–0.952) | 0.998 (—) | 0.994 (0.984–0.999) | 1.000 (—) | 0.999 (0.998–0.999) |
| Macro F1 (95% CI) | 0.829 (0.776–0.880) | 0.970 (—) | 0.748 (0.626–0.944) | 0.833 (—) | 0.865 (0.822–0.906) |
| Accuracy (95% CI) | 0.883 (0.835–0.923) | 0.997 (—) | 0.989 (0.969–0.999) | 1.000 (—) | 0.998 (0.997–0.999) |

**Notes:** Mismatch is the positive class. Confusion counts are weighted finite-population estimates, displayed as rounded whole numbers in the order true positive / false negative / false positive / true negative; annotated n is unweighted. Metrics use unrounded weighted counts and may therefore differ slightly from calculations using the displayed counts. Macro F1 gives equal weight to the match and mismatch classes. Parentheses report 95% stratified bootstrap confidence intervals for recall, both class-specific F1 scores, macro F1, and accuracy. Precision has no sampling-based interval for this finite population because every Qwen-predicted mismatch flag was annotated as a census; this does not account for annotation uncertainty or generalization beyond the analyzed population. An em dash in place of a confidence interval indicates that the bootstrap interval is not informative with the current annotations: no false negatives were observed in the sampled predicted-match records in those bands, so resampling cannot capture uncertainty about errors absent from the sample. Values of 1.000 are rounded and do not necessarily indicate perfect performance. Zero observed false negatives do not establish that no mismatches exist among unsampled predicted matches. The highest-similarity band contains only one human-confirmed mismatch among annotated records. The overall intervals also omit this source of uncertainty; Appendix A.6 (Table A5) illustrates its effect on recall.

## 6.4 Workload and performance across similarity thresholds

Similarity filtering substantially reduces Qwen processing volume, with a corresponding reduction in human-reference mismatch recall (Table 4). Across the examined cutoffs, precision remains comparatively stable, while recall increases as more pairs receive Qwen judgments. A strict cutoff below 0.35 processes only 1.5% of the analyzed pairs but has an estimated human-reference mismatch recall of about 0.51.

At a cutoff below 0.45, the workflow processes 561 pairs (3.0%) and achieves mismatch precision of 0.825, recall of 0.605 (95% stratified bootstrap CI 0.488–0.741), and F1 of 0.698 (95% CI 0.614–0.781). It retains 52 of the 57 human-confirmed mismatch flags produced by all-pairs Qwen processing, or 91.2%. This flag-retention rate is distinct from human-reference recall, as defined in Section 5.4. At this cutoff, the estimated 34.0 missed mismatches comprise 22.0 missed by Qwen among processed pairs and 12.0 excluded by the similarity threshold.

Raising the cutoff from 0.45 to 0.55 more than doubles the workload to 1,262 pairs (6.7%) and retains 56 of the 57 human-confirmed mismatch flags from all-pairs Qwen. Estimated recall and F1 rise to 0.651 and 0.727 at the 0.55 cutoff, compared with 0.663 and 0.731 for all-pairs Qwen. The point estimates attribute about 29 missed mismatches to Qwen among processed pairs and one to exclusion by the cutoff. This breakdown is sensitive to unobserved mismatches above 0.55: they would lower recall for both workflows and increase the number bypassed by the cutoff without changing flag retention (Appendix A.6, Table A5). These comparisons describe candidate rules in the analyzed population, not an independently validated optimal threshold.

**Table 4.** Performance of the complete two-stage workflow at candidate similarity thresholds.

| Cutoff | Sent to Qwen | TP / FN / FP / TN | Precision | Recall (95% CI) | F1 (95% CI) |
| --- | --- | --- | --- | --- | --- |
| <0.35 | 274 (1.5%) | 44.0 / 42.0 / 10.0 / 18,674.0 | 0.815 | 0.512 (0.413–0.627) | 0.629 (0.548–0.709) |
| <0.45 | 561 (3.0%) | 52.0 / 34.0 / 11.0 / 18,673.0 | 0.825 | 0.605 (0.488–0.741) | 0.698 (0.614–0.781) |
| <0.55 | 1,262 (6.7%) | 56.0 / 30.0 / 12.0 / 18,672.0 | 0.824 | 0.651 (0.526–0.798) | 0.727 (0.642–0.810) |
| All pairs | 18,770 (100%) | 57.0 / 29.0 / 13.0 / 18,671.0 | 0.814 | 0.663 (0.535–0.812) | 0.731 (0.646–0.813) |

**Notes:** Mismatch is the positive class. Counts are weighted finite-population estimates and are displayed to one decimal place in the order true positive / false negative / false positive / true negative. Precision has no sampling-based interval under this design because every Qwen-predicted mismatch flag was annotated and thresholding retains deterministic subsets of those census records; this does not account for annotator uncertainty or generalization beyond the analyzed population. Recall and F1 intervals use the stratified bootstrap. Cutoffs use strict less-than rules. These intervals do not capture possible misses in sampling cells with no observed misses. Table A5 shows how unobserved mismatches in the highest-similarity predicted-match cell would affect recall.

## 6.5 Title–abstract mismatch error patterns

**Missed mismatches.** The complete error inventory in Appendix A.5 (Table A4) includes coherent, publication-like abstracts that concern a different topic from the title, as well as cases involving generic notices, fragments, and corrupted title fields. Examples include a green-energy title paired with an abstract on multimodal logistics and seaport-terminal performance (R0189), and a title about a Prince of Wales paired with an anthology description about global sports stardom (R0349). Other missed mismatches involve a generic medication-update notice (R0028), a URL used as a title (R0029), and an affiliation-like title with missing spaces (R0285). These cases indicate that topical inconsistency and broader metadata corruption can overlap. Generic scholarly language or apparent thematic proximity may contribute to acceptance, but the error inventory alone does not establish why Qwen reached a particular judgment.

**False mismatch flags.** Reference-matching pairs include short, multilingual, quotation-based, excerpt-like, or only indirectly related texts. A medical-service title paired with a brief business-plan description (R0135), a title whose connection to a quotation about the double bind is implicit (R0179), and an individual photograph title paired with a collection-level description (R0452) illustrate differences in specificity and textual function. In R0326, the supplied abstract describes the organism and pleural empyema named in the title but ends with unrelated dengue text; Qwen flags the pair despite high embedding similarity. This example shows that high similarity does not preclude a false mismatch flag, although the appended material cannot be established as the cause of the judgment.

Many observed errors would not be clearly identifiable as errors from the supplied title and abstract alone. During evaluation annotation, the author checked the original publication when it was unclear whether a pair could belong together, following the protocol in Section 5.1; when the original publication was unavailable, uncertain pairs defaulted to a match. The error inventory therefore records disagreements with reference judgments informed, where needed, by external publication checks, rather than only relationships that are self-evident from the exported text. Truncation, generic descriptions, multilingual wording, and corrupted metadata can obscure both genuine relationships and genuine mismatches. Automated judgments based on the title and abstract alone may consequently lack evidence available during reference annotation.

Taken together, the errors suggest difficulties distinguishing meaningful title–abstract consistency from shared vocabulary, indirect context, and corrupted or incomplete metadata. The complete inventory covers all observed errors in the stratified evaluation sample, but its raw error counts are not weighted population estimates. The proposed mechanisms remain qualitative hypotheses requiring systematic coding and further validation. Interpretation should also retain the uncertainty associated with single-annotator reference judgments and the inclusive default for unresolved cases.

# 7. Discussion and limitations

## 7.1 Principal findings

The results support the central distinction between abstract validity and title–abstract consistency. The validity classifier identifies whether text functions as an abstract-like publication description, whereas the mismatch workflow asks whether otherwise usable text plausibly belongs to the accompanying title. Neither task subsumes the other: a valid abstract may belong to another publication, and publication-related text may match its title while failing the validity definition.

On the representative random test, the validity classifier achieves an invalid-class F1 of 0.857 and a valid-class F1 of 0.995. In this sample, 288 of 290 reference-valid abstracts are retained, corresponding to valid-class recall of 0.993 and a false-invalid rate of 0.69%. These results describe strong preservation of valid records. However, the invalid-class estimate rests on only 10 human-labeled invalid cases, so its wide confidence interval remains substantively important.

The targeted diagnostic set serves a different purpose. Its lower invalid-class F1 of 0.733 reflects deliberate enrichment for predicted-invalid and near-boundary records rather than a deterioration in population performance. The contrast between the two samples shows why representative estimation and targeted diagnosis should be reported separately: the random test estimates performance under the observed class imbalance, while the diagnostic set reveals failure modes that a random sample contains too rarely to examine in detail.

For title–abstract mismatch, weighted accuracy is 0.998 but mismatch-class F1 is 0.731. Match-class F1 is 0.999. The weighted confusion counts show that Qwen finds many mismatches while still missing 29 weighted cases and producing 13 weighted false flags. This balance is task-dependent and can be shifted by revising the prompt and decision criteria when a research application places a higher cost on missed mismatches than on false flags.

Evaluation of the complete two-stage rule shows that similarity filtering can substantially reduce Qwen workload, although retention of Qwen true-positive flags should not be confused with human-reference recall (Section 6.4).

## 7.2 Complementary screening signals

Embedding similarity and Qwen mismatch judgments contribute different information. Similarity is fast to compute across the entire analyzed collection and is useful for ranking records and concentrating review effort. It is not a calibrated mismatch probability: legitimate pairs may have low similarity because of broad titles, narrow applications, multilingual wording, brevity, or noise, while unrelated pairs may share disciplinary vocabulary.

Qwen provides the final binary judgment in the proposed two-stage mismatch workflow, but it can miss well-formed abstracts on entirely different topics and reject legitimate pairs whose relationship is indirect. The presence of errors in several similarity strata, including a false mismatch at high similarity, shows that neither signal should be treated as a substitute for the other. Similarity is best understood as an allocation mechanism for LLM review, while Qwen supplies a separate content-sensitive judgment.

The threshold comparison illustrates the difference between flag retention and absolute recall. The detailed workload and performance estimates are reported in Section 6.4. Unobserved mismatches in the highest-similarity predicted-match cell would not change these flag-retention results, but would lower absolute recall and could change whether most misses are attributable to cutoff exclusion or to Qwen decisions among processed pairs (Table A5).

## 7.3 Implications for use

The tools provide labels and scores that can support human review or automated filtering, depending on the intended application. False-invalid flags can disproportionately affect short, multilingual, issue-level, editorial, or otherwise unconventional descriptions. False mismatch flags can similarly affect pairs connected through broad titles, quotations, historical framing, or differences in specificity. Automatic exclusion could therefore remove useful records and introduce systematic bias into downstream retrieval, classification, or bibliometric analyses.

The prompts and decision rules favor retaining ambiguous records so that as few valid abstracts or legitimate title–abstract pairs as possible are flagged. This emphasis is intended to reduce false-positive flags, potentially at the expense of recall and class-specific F1; the present evaluation does not isolate its effect relative to a less-inclusive decision rule. This emphasis is an operational choice, not evidence of an intrinsic performance limit.

A high-recall workflow may route a larger share of records to review, whereas a high-precision workflow may use stricter thresholds and accept more missed problems. In either case, outputs should retain OpenAlex identifiers, scores, model labels, and provenance so that decisions remain auditable and reversible.

The framework is adaptable beyond the specific definitions used here. Prompts, negative examples, thresholds, models, and review policies can be changed to reflect different concepts of abstract usability or bibliographic consistency. Such adaptations create new decision rules and require independent validation; performance estimates from the present definitions should not be assumed to transfer.

### 7.4 Limitations

**Weak supervision.** The validity classifier learns from Qwen-generated labels and may reproduce systematic labeling errors. Agreement with the held-out weak-label partition measures imitation of the Qwen process, not independent accuracy. The human evaluations reduce this concern but remain limited in size. High agreement with Qwen-generated labels can therefore coexist with systematic disagreement from human judgments, especially if both the weak labels and student classifier share the same decision bias.

**Human reference labels.** All evaluation records were labeled by one annotator. Translation with Google Translate enabled judgments on unfamiliar languages but introduced an additional source of uncertainty. No inter-annotator agreement estimate is available, and ambiguous cases necessarily reflect the operational judgment of a single annotator.

**Population scope.** The sampled population excludes records with missing or empty reconstructed abstracts and records without titles. The findings therefore do not describe all OpenAlex works or the prevalence of abstract missingness. The mismatch estimates apply to the 18,770 records that passed the upstream validity classifier, not to an independently sampled population of all title–abstract pairs.

**Sampling and weighting.** The targeted validity set is not representative. The mismatch evaluation relies on stratified weighting and assumes that annotated records are representative within each sampling cell. Although the sampling cells cover the finite analyzed population, only 470 records were manually annotated. The threshold-specific precision, recall, and F1 estimates inherit this design and its within-cell representativeness assumption, and their uncertainty is important because the weighted number of human-reference mismatches is small. The examined cutoffs are candidate operational rules evaluated in this population, not deployment thresholds selected on an independent validation dataset. Estimates remain sensitive to annotation error and within-cell heterogeneity.

**Duplicates and dependence.** Cross-group checks use identifiers, normalized text, shingles, and a high similarity threshold, but they are heuristic. Heavily edited or short near-duplicates may remain, records are not fully deduplicated within each split beyond repeated OpenAlex IDs, and overlap with earlier experiments or model pretraining data is not established.

**Language and domain coverage.** The datasets span many languages and all four OpenAlex top-level domains, but coverage is uneven and predominantly English. The targeted validity set and unweighted mismatch sample contain larger non-English shares and are more concentrated in Social Sciences than their corresponding populations. Broad language coverage in Qwen, the embedding model, and mmBERT does not demonstrate equal performance across languages. Available subgroup sizes are generally insufficient for reliable language- or domain-specific estimates. Performance may also vary by publication year, abstract length, textual genre, and formatting style; the present evaluation does not support reliable estimates for these subgroups.

**Task definition.** The inclusive validity target is narrower than the full integrity taxonomy described by Kim et al. (2026). Placeholders and pure metadata map most directly to invalidity, whereas truncation, sparse content, wrong-section text, scrape artefacts, and unconventional genres require content-sensitive judgments and may remain valid. Results should not be interpreted as detecting every kind of abstract-integrity problem.

### 7.5 Future work

Future research could investigate how screening performance varies across languages and scientific domains, and whether shared prompts and thresholds transfer reliably between these settings. Evaluations with sufficient independently annotated cases within selected language–domain groups could distinguish variation associated with language and domain from differences in abstract length, publication genre, and metadata corruption. Comparisons should account for class prevalence and uncertainty, while a systematically coded error taxonomy could test whether the qualitative patterns identified here recur across groups. Such studies could establish when a common multilingual screening approach is adequate and when language- or domain-specific adaptation offers meaningful benefits.

Further work could also examine interactions between abstract-validity and title–abstract consistency screening. Joint evaluation on an independently annotated sample could quantify error propagation from upstream validity filtering and compare sequential with parallel screening. The threshold analysis also motivates investigating whether alternative model judgments, external publication evidence, or targeted human review can recover mismatches that remain undetected after similarity-based screening. Finally, downstream studies could assess whether flagging or filtering improves retrieval, topic modeling, classification, and bibliometric analyses, while examining potential losses of useful multilingual and unconventional publication descriptions.

## 8. Availability and reproducibility

The code, documentation, evaluation outputs, and identifier-level release data are publicly available in a GitHub repository. The repository contains the sampling and evaluation procedures, abstract-validity classifier and title–abstract screening components, both LLM prompts, analysis notebooks, environment specifications, and instructions for reproducing the workflow. The code is released under the MIT licence. If you use this framework, please cite this paper. Citation details are also available in the GitHub repository.

The public machine-readable release dataset contains OpenAlex work identifiers, validity labels, classifier scores, title–abstract similarities, Qwen judgments, human reference labels, sampling information, analysis weights, and aggregate evaluation results. Project-created labels, scores, and evaluation metadata are released under CC0 1.0. Publication titles and abstract text are excluded from that dataset because of potential copyright restrictions. This exclusion does not describe the manuscript itself: the appendices reproduce selected titles and passages from the evaluated records to illustrate screening decisions and errors. The CC0 dedication applies only to project-created labels, scores, and evaluation metadata, not to the quoted publication text.

The fine-tuned mmBERT-base abstract-validity classifier is publicly available on Hugging Face, together with its tokenizer, configuration, model card, and training provenance, under the MIT licence. The GitHub repository records the exact revisions of the fine-tuned classifier and the upstream models used for weak-label generation, fine-tuning, and embedding computation. The model documentation describes the training data, decision threshold, intended uses, and evaluation limitations.

The release distinguishes *reproduction of the reported evaluation* from *rerunning data collection and model inference*. Released predictions, human reference labels, sampling information, and analysis weights support recalculation of the reported evaluation metrics without retrieving publication text or rerunning the models. Repeating the original annotation, training, or inference stages, however, requires the corresponding title and abstract text. OpenAlex is continuously updated, and records retrieved using the released identifiers may differ from those downloaded on November 16, 2026. The released labels therefore describe the analyzed snapshot, not necessarily the current contents of a live record. Neither retrieving the same identifiers nor repeating the sampling procedure guarantees recovery of the original text. Rerunning the workflow on newly retrieved or newly sampled records constitutes a new application of the screening procedure and need not reproduce the original predictions or performance estimates.

The released validity and title–abstract screening tools support both independent and sequential use. Standalone validity screening requires abstract text and a record identifier and returns a validity label and score. Title–abstract screening supports both all-pairs Qwen processing and the thresholded workflow described in Sections 4.3–4.4; the sequential configuration restricts mismatch analysis to records classified as valid. The repository documentation specifies the required inputs, output fields, arguments, and execution steps for each workflow.

The release includes an Apptainer container definition with a base image pinned by digest, pinned dependencies, and an environment-validation procedure. The tested configuration described in Section 4.5 documents the environment used for the study rather than a universal minimum hardware requirement. The validity-inference and embedding stages are comparatively lightweight, whereas Qwen annotation requires a large-memory GPU configuration; changes in hardware, quantization, or the execution environment may affect feasibility and runtime. End-to-end execution requires the relevant model weights, an OpenAlex API key, and eligible input records, but does not require access to the institutional cluster used in the original analysis. New applications should record the retrieval date, sampling seed where applicable, code and model revisions, environment, and decision thresholds.

## 9. Conclusion

Abstract validity and title–abstract consistency are distinct data-quality problems that require separate decision rules. This study operationalizes both tasks in a reproducible screening pipeline: a multilingual mmBERT-base classifier identifies clearly non-abstract content, while Qwen3-Embedding-4B similarity and Qwen3.6 mismatch judgments provide complementary signals for title–abstract review.

On the representative 300-record validity test, the classifier achieves an invalid-class F1 of 0.857, while the deliberately difficult 100-record diagnostic set yields an invalid-class F1 of 0.733.

For the finite population of 18,770 analyzed title–abstract pairs, weighted evaluation of Qwen judgments yields a mismatch-class F1 of 0.731 and weighted accuracy of 0.998.

The measured runtimes support a scalable staged workflow. In the retrospective evaluation, the 0.55 cutoff would have routed 6.7% of pairs to Qwen and retained 56 of the 57 human-confirmed mismatch flags from all-pairs Qwen. Retaining Qwen’s successful flags is not the same as recovering all actual mismatches: absolute recall is sensitive to unobserved high-similarity mismatches (Table A5).

The released tools and supporting material described in Section 8 enable reuse and evaluation of the framework. By separating the two tasks, evaluating rare classes explicitly, and preserving human oversight, the pipeline offers a practical basis for transparent quality screening in OpenAlex and related scholarly metadata collections.

## Acknowledgements

This research was conducted at the Swedish Excellence Center for Computational Social Science (SweCSS) and ETH Zürich. It was funded by the Swedish Research Council (grant 2022-06611) and the Swiss National Science Foundation (grant 232951). Computational resources were provided by the National Academic Infrastructure for Supercomputing in Sweden (NAISS), which is funded by the Swedish Research Council.

## References

Alonso-Álvarez, Patricia, and Nees Jan van Eck. 2025. ‘Coverage and Metadata Completeness and Accuracy of African Research Publications in OpenAlex: A Comparative Analysis’. *Quantitative Science Studies* 6 (December): 1336–57. https://doi.org/10.1162/QSS.a.396.

Céspedes, Lucía, Diego Kozlowski, Carolina Pradier, et al. 2025. ‘Evaluating the Linguistic Coverage of OpenAlex: An Assessment of Metadata Accuracy and Completeness’. *Journal of the Association for Information Science and Technology* 76 (6): 884–95. https://doi.org/10.1002/asi.24979.

Culbert, Jack H., Anne Hobert, Najko Jahn, et al. 2025. ‘Reference Coverage Analysis of OpenAlex Compared to Web of Science and Scopus’. *Scientometrics* 130 (4): 2475–92. https://doi.org/10.1007/s11192-025-05293-3.

Delgado-Quirós, Lorena, and José Luis Ortega. 2024. ‘Completeness Degree of Publication Metadata in Eight Free-Access Scholarly Databases’. *Quantitative Science Studies* 5 (1): 31–49. https://doi.org/10.1162/qss_a_00286.

Doğan, Güleda, and Ayça Nur Sezen. 2026. ‘OpenAlex in Focus: Metadata Quality of Publication Type and Language Fields in an Open Peer Review Corpus’. *Information Research an International Electronic Journal* 31 (iConf): 1011–20. https://doi.org/10.47989/ir31iConf64207.

Gómez, Joaquin, and Pere-Pau Vázquez. 2022. ‘An Empirical Evaluation of Document Embeddings and Similarity Metrics for Scientific Articles’. *Applied Sciences* 12 (11): 5664. https://doi.org/10.3390/app12115664.

Haupka, Nick. 2026. ‘Presenting a Classifier to Improve the Identification of Research Journal Publications in OpenAlex’. *Scientometrics* 131 (2): 925–41. https://doi.org/10.1007/s11192-025-05524-7.

Hauschke, Christian, and Serhii Nazarovets. 2026. ‘(Non-)Retracted Academic Papers in OpenAlex’. *Journal of Information Science* 52 (4): 993–97. https://doi.org/10.1177/01655515251322478.

Kim, Seorin, Vincent Holst, and Vincent Ginis. 2026. ‘One in Eight OpenAlex Abstracts Has Integrity Issues’. arXiv:2605.20168. Preprint, arXiv, May 19. https://doi.org/10.48550/arXiv.2605.20168.

Marone, Marc, Orion Weller, William Fleshman, Eugene Yang, Dawn Lawrie, and Benjamin Van Durme. 2025. ‘mmBERT: A Modern Multilingual Encoder with Annealed Language Learning’. arXiv:2509.06888. Preprint, arXiv, September 8. https://doi.org/10.48550/arXiv.2509.06888.

Mysore, Sheshera, Arman Cohan, and Tom Hope. 2022. ‘Multi-Vector Models with Textual Guidance for Fine-Grained Scientific Document Similarity’. In *Proceedings of the 2022 Conference of the North American Chapter of the Association for Computational Linguistics: Human Language Technologies*, edited by Marine Carpuat, Marie-Catherine de Marneffe, and Ivan Vladimir Meza Ruiz. Association for Computational Linguistics. https://doi.org/10.18653/v1/2022.naacl-main.331.

Priem, Jason, Heather Piwowar, and Richard Orr. 2022. ‘OpenAlex: A Fully-Open Index of Scholarly Works, Authors, Venues, Institutions, and Concepts’. arXiv:2205.01833. Preprint, arXiv, June 17. https://doi.org/10.48550/arXiv.2205.01833.

Qwen Team. 2026. *Qwen3.6-35B-A3B: Agentic Coding Power, Now Open to All*. April 15. https://qwen.ai/blog?id=qwen3.6-35b-a3b.

Spiero, I., A. M. Leeuwenberg, K. G. M. Moons, L. Hooft, and J. A. A. Damen. 2025. ‘Write Your Abstracts Carefully—The Impact of Abstract Reporting Quality on Findability by Semi-Automated Title-Abstract Screening Tools’. *Journal of Clinical Epidemiology* 188 (December): 111987. https://doi.org/10.1016/j.jclinepi.2025.111987.

Steck, Harald, Chaitanya Ekanadham, and Nathan Kallus. 2024. ‘Is Cosine-Similarity of Embeddings Really About Similarity?’ *Companion Proceedings of the ACM Web Conference 2024* (New York, NY, USA), WWW ’24, May 13, 887–90. https://doi.org/10.1145/3589335.3651526.

Sun, Jianxin, and Haichuan Liu. 2026. ‘Zero-Shot Annotation by Large Language Model with Serial Correction of Mixed Label Corruption for Weakly Supervised Financial News Classification’. *Information* 17 (9): 864. https://doi.org/10.3390/info17090864.

Tekumalla, Ramya, and Juan M. Banda. 2023. ‘Leveraging Large Language Models and Weak Supervision for Social Media Data Annotation: An Evaluation Using COVID-19 Self-Reported Vaccination Tweets’. In *HCI International 2023 – Late Breaking Papers*, edited by Hirohiko Mori, Yumi Asahi, Adela Coman, Simona Vasilache, and Matthias Rauterberg. Springer Nature Switzerland. https://doi.org/10.1007/978-3-031-48044-7_26.

Umar, Sitti Mawaddah, Ingrid Nurtanio, and Zahir Zainuddin. 2024. ‘Analysis of Consistency and Structure of Scholarly Papers Using Natural Language Processing’. *2024 International Seminar on Intelligent Technology and Its Applications (ISITIA)*, July, 190–95. https://doi.org/10.1109/ISITIA63062.2024.10668165.

Zhang, Yanzhao, Mingxin Li, Dingkun Long, et al. 2025. ‘Qwen3 Embedding: Advancing Text Embedding and Reranking Through Foundation Models’. arXiv:2506.05176. Preprint, arXiv, June 11. https://doi.org/10.48550/arXiv.2506.05176.

# Appendix

## A.1 Abstract-validity labeling prompt

```
PROMPT = ("""
You are an expert research assistant trained to classify texts.

Your task is to determine whether the given text can reasonably be
considered a valid abstract or abstract-like content of a scientific
publication.

Be highly inclusive in your classification:
ANY text that contains information related to a publication should be
considered valid. This includes (but is not limited to):
- summaries of the study
- descriptions of objectives, methods, data, or results
- conclusions or interpretations
- partial, truncated, or poorly formatted abstracts
- background or contextual descriptions of the research
- extended snippets that clearly describe the work, even if incomplete

Even if the text is noisy, unstructured, or only partially informative,
label it as valid ("1") as long as it is clearly related to the content of
a scientific publication.

Only label as invalid ("0") in clearly non-abstract cases, such as:
- missing, empty, or nonsensical text
- corrupted or unreadable content
- purely bibliographic metadata (e.g., only title, authors, affiliations,
DOI)
- content unrelated to any publication (e.g., random text, UI elements,
disclaimers)

When unsure, default to labeling as valid ("1").

Output:
- After thinking, output ONLY the digit 1 or 0 as your final answer.
- No preamble or explanation in the final answer.
"""
```

## A.2 Title–abstract mismatch prompt

```
PROMPT = """
You are an expert in academic writing and scientific publications.
Your task is to determine whether the following title and abstract could
reasonably belong to the same scientific publication.

Labels:
- Output 1 if the title and abstract are broadly consistent in topic,
theme, or research area.
- Output 0 ONLY if the title and abstract are clearly unrelated or refer to
entirely different subjects.

Guidelines:
- Be generous in your judgment: as long as there is a reasonable topical
overlap, label as 1.
- Minor mismatches, differences in wording, emphasis, scope, or level of
detail should be ignored.
```

```
- If the title is general and the abstract is more specific (or vice
versa), this is acceptable.
- If either the title or abstract is vague, incomplete, poorly formatted,
or noisy, assume they could still belong together unless there is strong
evidence otherwise.
- Reviews, summaries, or meta-analyses may closely resemble their titles;
this is acceptable.
- The abstract may sometimes contain introductory text, fragments, or non-
standard structure; this is acceptable.
- Only assign 0 when the topics clearly do not match (e.g., completely
different fields, methods, or subject matter with no meaningful overlap).

After thinking, return ONLY the digit 1 or 0 as your final answer.
Do not include an explanation or any other text in the final answer.
"""
```

## A.3 Language and domain distributions

Tables A1 and A2 report the composition of the validity training set, random validity test, targeted validity diagnostic set, mismatch analyzed population, and stratified mismatch evaluation sample. Language is taken from the OpenAlex language field, and scientific domain is derived from the available top-level OpenAlex domain assignment.

**Table A1.** Language composition of the study datasets, reported as count (percent). Languages are shown separately when they account for at least 1.0% of any included dataset; all remaining language codes are combined as Other languages.

**Panel A. Validity datasets**

| Language code | Validity training set (n=20,000) | Random validity test (n=300) | Targeted validity diagnostic set (n=100) |
| --- | --- | --- | --- |
| en | 15,035 (75.2%) | 231 (77.0%) | 56 (56.0%) |
| zh | 728 (3.6%) | 7 (2.3%) | 18 (18.0%) |
| es | 722 (3.6%) | 6 (2.0%) | 6 (6.0%) |
| de | 365 (1.8%) | 7 (2.3%) | 5 (5.0%) |
| fr | 438 (2.2%) | 10 (3.3%) | 5 (5.0%) |
| pt | 494 (2.5%) | 6 (2.0%) | 3 (3.0%) |
| id | 447 (2.2%) | 4 (1.3%) | 1 (1.0%) |
| ja | 200 (1.0%) | 4 (1.3%) | 1 (1.0%) |
| ru | 335 (1.7%) | 7 (2.3%) | 0 (0.0%) |
| ko | 185 (0.9%) | 5 (1.7%) | 0 (0.0%) |
| it | 83 (0.4%) | 0 (0.0%) | 0 (0.0%) |
| pl | 85 (0.4%) | 1 (0.3%) | 0 (0.0%) |
| ceb | 1 (0.0%) | 0 (0.0%) | 1 (1.0%) |
| cs | 27 (0.1%) | 0 (0.0%) | 1 (1.0%) |
| da | 22 (0.1%) | 0 (0.0%) | 1 (1.0%) |

| Language code | Validity training set (n=20,000) | Random validity test (n=300) | Targeted validity diagnostic set (n=100) |
| --- | --- | --- | --- |
| el | 14 (0.1%) | 0 (0.0%) | 1 (1.0%) |
| la | 2 (0.0%) | 0 (0.0%) | 1 (1.0%) |
| th | 61 (0.3%) | 3 (1.0%) | 0 (0.0%) |
| Other languages | 756 (3.8%) | 9 (3.0%) | 0 (0.0%) |

**Panel B. Mismatch datasets**

| Language code | Mismatch analyzed population (n=18,770) | Stratified mismatch evaluation sample (n=470) |
| --- | --- | --- |
| en | 14,323 (76.3%) | 302 (64.3%) |
| zh | 617 (3.3%) | 29 (6.2%) |
| es | 660 (3.5%) | 29 (6.2%) |
| de | 307 (1.6%) | 23 (4.9%) |
| fr | 287 (1.5%) | 23 (4.9%) |
| pt | 477 (2.5%) | 6 (1.3%) |
| id | 442 (2.4%) | 8 (1.7%) |
| ja | 190 (1.0%) | 11 (2.3%) |
| ru | 316 (1.7%) | 3 (0.6%) |
| ko | 185 (1.0%) | 5 (1.1%) |
| it | 76 (0.4%) | 7 (1.5%) |
| pl | 77 (0.4%) | 5 (1.1%) |
| ceb | 1 (0.0%) | 0 (0.0%) |
| cs | 24 (0.1%) | 1 (0.2%) |
| da | 20 (0.1%) | 2 (0.4%) |
| el | 13 (0.1%) | 0 (0.0%) |
| la | 1 (0.0%) | 0 (0.0%) |
| th | 60 (0.3%) | 2 (0.4%) |
| Other languages | 694 (3.7%) | 14 (3.0%) |

**Notes:** Language codes are preserved as recorded in the OpenAlex language field rather than harmonized. Consequently, variants such as zh, zh-cn, and 中文 remain distinct in the underlying data; codes below the display threshold are included in Other languages. Percentages for Other languages are calculated from counts and may differ slightly from sums of displayed percentages because of rounding. The targeted validity diagnostic set and stratified mismatch evaluation sample were deliberately selected; their observed distributions are not population estimates. The mismatch evaluation sample column reports unweighted sample composition.

**Table A2.** Scientific-domain composition of the study datasets, reported as count (percent).

| Scientific domain | Validity training set (n=20,000) | Random validity test (n=300) | Targeted validity diagnostic set (n=100) | Mismatch analyzed population (n=18,770) | Stratified mismatch evaluation sample (n=470) |
| --- | --- | --- | --- | --- | --- |
| Social Sciences | 6,899 (34.5%) | 110 (36.7%) | 59 (59.0%) | 6,185 (33.0%) | 253 (53.8%) |
| Physical Sciences | 6,118 (30.6%) | 75 (25.0%) | 20 (20.0%) | 5,967 (31.8%) | 103 (21.9%) |
| Health Sciences | 4,369 (21.8%) | 73 (24.3%) | 10 (10.0%) | 4,201 (22.4%) | 79 (16.8%) |
| Life Sciences | 2,479 (12.4%) | 39 (13.0%) | 9 (9.0%) | 2,406 (12.8%) | 34 (7.2%) |
| Missing | 135 (0.7%) | 3 (1.0%) | 2 (2.0%) | 11 (0.1%) | 1 (0.2%) |

**Notes:** Missing indicates that no top-level OpenAlex domain assignment was available. The targeted validity diagnostic set and stratified mismatch evaluation sample are enriched samples. The mismatch evaluation sample column is unweighted and should not be interpreted as the domain distribution of the 18,770-record analyzed population.

## A.4 Abstract-validity error inventory

Table A3 lists every error in the supplied abstract-validity error export, retaining evaluation-group membership and error direction. The subsequent narrative examples illustrate the qualitative interpretations in Section 6.2 and are not an additional complete inventory. Complete coverage of observed errors does not establish population-level frequencies of particular failure mechanisms.

The inventory contains two false-invalid flags and one false-valid prediction from the random test, and 13 false-invalid flags and 14 false-valid predictions from the targeted diagnostic set. These counts agree with the confusion counts in Section 6.1. The random and targeted groups have different selection designs and should not be pooled to estimate population-level error frequencies.

**Table A3.** Complete supplied inventory of abstract-validity classification errors.

| Group / error | Record / title | Supplied text excerpt | Validity score | Qualitative interpretation |
| --- | --- | --- | --- | --- |
| Random / False-invalid | W7211223494<br>Wisconsin magazine of history: Volume 66, number 3, spring, 1983 | This issue includes two articles on lumbering in Wisconsin | 0.014 | Issue-level content summary. |
| Random / False-invalid | W2987530796<br>Markus Gabriel, POURQUOI LA PENSÉE HUMAINE EST INÉGALABLE . La philosophie met l’intelligence artificielle au défi | Encouraging people to organize themselves and become agents of change | 0.150 | Publication-related description; possible title inconsistency is a separate task. |
| Random / False-valid | W4255382139<br>1. Benjamin Norton to Richard Smith and [in Smith’s absence] Thomas More | My very good frendes I deferred my wrightinge soe long | 0.937 | Historical letter text rather than a |

| Group / error | Record / title | Supplied text excerpt | Validity score | Qualitative interpretation |
| --- | --- | --- | --- | --- |
| | (8 May 1609) (AAWA VIII, no. 106, pp. 499–500. Holograph) | | | description of the publication. |
| Targeted / False-invalid | W2512091703<br>Nurses’ own worst enemy | NHS personnel manager Eric Caines has been widely criticised | 0.055 | Brief news-like description. |
| Targeted / False-invalid | W1711815415<br>An Air of Gaiety and Zest | ON NOVEMBER 8, 1956, David Wallace, Manager of Marketing Research | 0.253 | Unconventional opening passage; reference-valid boundary case. |
| Targeted / False-invalid | W2007945444<br>BRIDGES IN THE CONSUMER’S INTEREST A DECADE IN REVIEW | As the editorial gavel passes from Helen to Johanna, let’s review progress | 0.109 | Editorial retrospective. |
| Targeted / False-invalid | W2895940454<br>FUSE-GT – NIDECKER | Featuring a molded, glass-filled Nylon baseplate | 0.187 | Product description; reference-valid under the inclusive rule. |
| Targeted / False-invalid | W4298884208<br>Manual de los Reglamentos del Agua en Florida: Ley de Control de Sustancias Tóxicas | Este manual está diseñado para proporcionar un resumen exacto, actual y autorizado | 0.221 | Mixed-language manual and series description. |
| Targeted / False-invalid | W2494522421<br>统领茶叶零售市场(之三) 占领茶叶零售市场 | 上期我们谈到了吉尔曼和哈特福德两个人创立发展了大西洋和太平洋茶叶公司 | 0.054 | Chinese-language narrative reporting; reference-valid. |
| Targeted / False-invalid | W1138303011<br>谱写数控华章 竞赛成绩斐然——第二届全国数控技能大赛在京落下帷幕 | 由劳动和社会保障部、教育部、科技部、国防科工委 | 0.005 | Chinese-language event reporting; reference-valid. |
| Targeted / False-invalid | W7205418767<br>Horace G. Whitney letter to Orson F. Whitney | Materials include correspondence from Orson F. Whitney to his brother Horace G. Whitney | 0.155 | Archival description of correspondence, not reproduced letter text. |
| Targeted / False-invalid | W2337810633<br>甘肃省档案局（馆）开展保持共产党员先进性教育活动 | [本刊讯]1月27日,甘肃省档案局(馆)召开共产党员先进性教育动员大会. | 0.010 | Chinese-language institutional news; reference-valid. |

| Group / error | Record / title | Supplied text excerpt | Validity score | Qualitative interpretation |
| --- | --- | --- | --- | --- |
| Targeted / False-invalid | W1018304395<br>远方光电:“破净”转让股份 涉嫌利益输送 | 在《远方光电:潘氏家族的提款机》一文中 | 0.198 | Chinese-language reporting; reference-valid. |
| Targeted / False-invalid | W7210847974<br>USSR_IN_CONSTRUCTION_1938_11-12_NOV-DEC-p040 | Focuses on Kiev, the capital of the Ukrainian Soviet Socialist Republic. | 0.218 | Issue or item description including visual content. |
| Targeted / False-invalid | W7213937074<br>MPEC 2026-S119 : 2026 RL96 | The Minor Planet Electronic Circulars contain information on unusual minor planets | 0.060 | Series-level scope and publisher description. |
| Targeted / False-invalid | W243535117<br>粮食明珠 遮放贡米——潞西市遮放贡米有限责任公司发展情况调查报告 | 最近德宏调查队组织人员对潞西市遮放贡米有限责任公司的创业发展情况进行了一次调查 | 0.007 | Chinese-language report opening; reference-valid. |
| Targeted / False-valid | W2801387656<br>Luigi Bobbio: A Mentor Between Fieldwork and Public Action | For Symposium abstract is not required | 0.871 | Explicit no-abstract placeholder. |
| Targeted / False-valid | W1948050442<br>OVAL BLOOD CELLS IN HUMAN SUBJECTS TESTED FOR LINKAGE WITH TASTE FOR PTC, MID-DIGITAL HAIR, HAIR COLOR, A-B AGGLUTINOGENS, AND SEX | Barbara S Burks, Helen Wyandt; OVAL BLOOD CELLS IN HUMAN SUBJECTS | 0.567 | Authors and title fragment rather than abstract content. |
| Targeted / False-valid | W7125469418<br>JOHN ELLIS JONES | Acknowledgements: The assistance of Catrin Ellis Jones and Rhodri Ellis Jones | 0.523 | Acknowledgements rather than an abstract-like description. |
| Targeted / False-valid | W70889433<br>La participación de los alumnos en los centros: Sentido y realidad | Monográfico con el título: 'Asociacionismo estudiantil y participación de los estudiantes'. Resumen basado en el de la publicación | 0.968 | Editorial or bibliographic note; check boundary against inclusive rule. |
| Targeted / False-valid | W583848386<br>TRENDS THAT ARE CHANGING THE FLEET MANAGEMENT INDUSTRY. | SUBTITLE: WHEELS PRESIDENT JIM FRANK SEES DRIVER PRODUCTIVITY | 0.722 | Explicit subtitle; treated as bibliographic metadata. |
| Targeted / False-valid | W4245875762<br>作物学の国際農業への貢献 | 日本作物学会 第 230 回講演会シンポジウム 1 | 0.836 | Japanese symposium program with |

| Group / error | Record / title | Supplied text excerpt | Validity score | Qualitative interpretation |
| --- | --- | --- | --- | --- |
| | | 作物学の国際農業への貢献 | | numbered contributions. |
| Targeted / False-valid | W2472531868<br>Three poems: In conclusion; Samaritan; Tipple | I know the melancholy of copy centres, of hollow men with yellowed papers | 0.692 | Poetic source-text excerpt. |
| Targeted / False-valid | W4415718347<br>The Impact of Government Transfers on Household Consumption in Thailand | The Journal of Southeast Asian Economies (JSEAE) is a peer-reviewed journal | 0.821 | Journal-level scope boilerplate rather than an article description. |
| Targeted / False-valid | W73644711<br>Review of The Cree Language Is Our Identity: The La Range Lectures af Sarah Whitecalf | The late Sarah Whitecalf was born on the Moosomin Reserve in Western Saskatchewan in 1919 | 0.965 | Biographical passage; check boundary against inclusive rule. |
| Targeted / False-valid | W2810914774<br>Chemosymbiotic bivalves from the late Pliocene Stirone River hydrocarbon seep complex in northern Italy | Chemosymbiotic bivalves from the late Pliocene Stirone River hydrocarbon seep complex in northern Italy | 0.895 | Title duplication without additional information. |
| Targeted / False-valid | W2210518262<br>Mariners : help wanted | Subtitle: Crowley Maritime’s Jenifer Kimble writes about the difficulties in recruiting and retaining the next generation of mariners. | 0.590 | Explicit subtitle; treated as bibliographic metadata. |
| Targeted / False-valid | W2606836338<br>The Transformation of Our Back Yard | It was truly a case of the old saying | 0.929 | First-person narrative source-text excerpt. |
| Targeted / False-valid | W2022583432<br>Presence for the preservation of DMT: Reflections on the Korean Dance Therapy Association’s 20th anniversary international conference 2013 | High up in the Korean hills outside Seoul I sat in the grounds of a beautiful Buddhist temple | 0.669 | First-person conference narrative; reference-invalid boundary case. |
| Targeted / False-valid | W2389974869<br>ΘΕΑΤΡΙΚΗ ΑΝΑΠΑΡΑΣΤΑΣΗ ΘΕΜΑΤΩΝ ΑΠΟ ΤΟ ΠΡΟΓΡΑΜΜΑ ΣΠΟΥΔΩΝ | ΘΕΑΤΡΙΚΕΣ ΕΦΑΡΜΟΓΕΣ ΚΑΙ ΔΙΔΑΚΤΙΚΗ ΤΗΣ ΦΥΣΙΚΗΣ Ι | 0.691 | Course-title and institutional affiliation-like text. |

**Notes:** False-invalid denotes reference-valid text predicted invalid; false-valid denotes reference-invalid text predicted valid. With invalid as the positive class, these are false positives and false negatives, respectively. The source export uses the opposite positive-class convention in its error-type labels. Validity scores are reproduced to three decimals for display and are not calibrated probabilities. Excerpts are shortened selections from the supplied text, not reconstructions of complete abstracts; several supplied entries are themselves truncated. Record identifiers retain the OpenAlex work identifier. Interpretations are provisional qualitative descriptions, not validated taxonomy codes. The table reports the original reference labels used to calculate the evaluation metrics.

**Abstract validity: valid but predicted invalid.** *Wisconsin magazine of history: Volume 66, number 3, spring, 1983* is represented by a one-sentence issue summary. *MPEC 2026-S119 : 2026 RL96* describes the scope and publisher of the Minor Planet Electronic Circulars. *Nurses’ own worst enemy* contains a brief description of a personnel-management controversy. These records lack conventional abstract structure but convey publication-related information under the inclusive rule.

**Abstract validity: invalid but predicted valid.** The text for *Chemosymbiotic bivalves from the late Pliocene Stirone River hydrocarbon seep complex in northern Italy* repeats the title without adding publication information. *Luigi Bobbio: A Mentor Between Fieldwork and Public Action* contains only the placeholder “For Symposium abstract is not required.” Other false-valid examples include a seventeenth-century letter, a first-person backyard narrative, and a Japanese symposium program.

## A.5 Title–abstract mismatch error inventory

Table A4 lists every error in the supplied title–abstract mismatch evaluation error export. It retains the evaluation and OpenAlex work identifiers, human-reference and predicted labels, similarity strata, similarity scores, titles, and selected excerpts from the supplied abstract text. The narrative examples following the table are selected illustrations supporting Section 6.5, not a second complete inventory.

**Table A4.** Complete supplied inventory of title–abstract mismatch detection errors.

| Error / labels | Evaluation / work ID | Similarity stratum / score | Title | Abstract text excerpt |
| --- | --- | --- | --- | --- |
| False mismatch<br>Gold: 1; predicted: 0 | R0017<br>W1555811878 | similarity_lt_0.35<br>0.178 | The Spanish Heritage in the United States by Darío FernándezFlórez | legislative timing, required ratification, and influential personalities.The author gives special credit to President Ulysses S |
| Missed mismatch<br>Gold: 0; predicted: 1 | R0028<br>W4251489533 | similarity_lt_0.35<br>0.192 | Paroxetine May Increase Birth Defects | Medication Update alerts readers to new drug approvals and other timely drug information. Healthcare providers should not make clinical decisions from these announcements, as they are not comprehensive. |
| Missed mismatch<br>Gold: 0; predicted: 1 | R0029<br>W4393288655 | similarity_lt_0.35<br>0.188 | http://www.revistanavigator.com.br/navig12/dossie/N12_dossie6.html | Chineses developed peculiar relations with Brazil, even so they did not represent a great immigratory chain. […] |
| Missed mismatch<br>Gold: 0; predicted: 1 | R0079<br>W1158257965 | similarity_lt_0.35<br>0.305 | 知天命，接地气的“新乡村路线” 台湾坪林“蓝鹊茶实践” | 一 召唤“知天命接地气”的城乡综合营造专业者 […] |

| Error / labels | Evaluation / work ID | Similarity stratum / score | Title | Abstract text excerpt |
| --- | --- | --- | --- | --- |
| Missed mismatch<br>Gold: 0; predicted: 1 | R0090<br>W2323374126 | similarity_0.45_to_0.55<br>0.454 | Recent Aspects on Quantitative Organic Elemental Analysis | 1. 小 量 分析(Semimicro-analysis)15-100 mg 2. 微 量 分析(Micro-analysis) 3-5 mg 3. 超 微 量 分析 |
| False mismatch<br>Gold: 1; predicted: 0 | R0118<br>W2608062867 | similarity_lt_0.35<br>0.288 | RYZYKO GOSPODARCZE PRZY NIEPRAWIDŁOWEJ WYCENIE PRODUKTÓW | Streszczenie: W poniższym opracowaniu poruszona została tematyka zrównoważonego rozwoju społeczeństwa informacyjnego. […] |
| False mismatch<br>Gold: 1; predicted: 0 | R0135<br>W2776595603 | similarity_lt_0.35<br>0.219 | Desarrollo de un servicio médico, mediante la utilización de hirudo medicinalis | Desarrollar satisfactoriamente la etapa de preincubacion del negocio mediante la configuracion de un plan de negocios |
| False mismatch<br>Gold: 1; predicted: 0 | R0140<br>W2565331271 | similarity_lt_0.35<br>0.260 | Entrepreneurship and China: History of Policy Reforms and Institutional Development | China is like a sleeping giant. And when she awakes, she shall astonish the world.--Napoleon Bonaparte, 1803 […] |
| Missed mismatch<br>Gold: 0; predicted: 1 | R0149<br>W4406335305 | similarity_lt_0.35<br>0.302 | Contributions à une heuristique trinitaire | In this article we propose to identify, from a psychodynamic perspective, some clinical points of reference for the use of video games within the frame of a mediated therapeutic group with adolescents […] |
| False mismatch<br>Gold: 1; predicted: 0 | R0179<br>W127190024 | similarity_lt_0.35<br>0.329 | Si j'étais Tibétain... | Dans les annees 70, l'anthropologue americain Gregory Bateson decrivait ce qu'il appelait le bind, le double lien, a travers cette formule : je t'ordonne d'etre libre. |
| Missed mismatch<br>Gold: 0; predicted: 1 | R0189<br>W4321598414 | similarity_lt_0.35<br>0.311 | RESEARCH OF THE REGULARITIES OF “GREEN” ENERGY AND THE WORLD TRENDS OF ITS DEVELOPMENT | Мета. Стаття спрямована на визначення чинників, що впливають на ефективність діяльності морських портових терміналів […] |

| Error / labels | Evaluation / work ID | Similarity stratum / score | Title | Abstract text excerpt |
| --- | --- | --- | --- | --- |
| Missed mismatch<br>Gold: 0; predicted: 1 | R0204<br>W2171648954 | similarity_lt_0.35<br>0.262 | Procesos de argumentación en situaciones cotidianas: una perspectiva crítica | Con las I Jornadas de Psicología del Pensamiento se pretendió llevar a cabo una reunión científica […] |
| Missed mismatch<br>Gold: 0; predicted: 1 | R0222<br>W2496305201 | similarity_lt_0.35<br>0.299 | A central dilemma in the mental health sector: structural imbalance | a breakdown in communication between neurons and glia, which occurs most potently at the tripartite synapse. […] |
| Missed mismatch<br>Gold: 0; predicted: 1 | R0235<br>W4226294155 | similarity_lt_0.35<br>0.255 | LINGUISTIC ASPECT OF THE CONCEPT “MENTAL ACTIVITY” | Закарпатські філологічні студії 14) характеристика схвалення.Наприклад: They went back full of praise […] |
| Missed mismatch<br>Gold: 0; predicted: 1 | R0285<br>W2188219927 | similarity_lt_0.35<br>0.332 | Electrical,ComputerandSystemsEngineeringDepartment RensselaerPolytechnicInstitute | We considerthe performanceof shortconstraint-length convolutionalcodesin conjunction withcoherentBPSKmodulationin impulsiveor burstnoisechannelswhen an imperfecterasure mechanismis usedto exorcisesymbolscontaminated by noisehits. […] |
| False mismatch<br>Gold: 1; predicted: 0 | R0326<br>W2947662727 | similarity_gt_0.55<br>0.727 | Streptococcus constellatus: uncommon cause of pleural empyema | Reportamos el caso de un escolar con empiema pleural causado por este microorganismo en asociación a anaerobios. […] Conclusión: En los últimos 5 años, la enfermedad del dengue produce u […] |
| False mismatch<br>Gold: 1; predicted: 0 | R0328<br>W3038681809 | similarity_lt_0.35<br>0.236 | Dando vuelta la clase para fomentar el aprendizaje autogestionado : una nueva manera de aprender informática | Las tecnologías de la información y la comunicación (TIC) pueden contribuir a acelerar el cumplimiento de cada uno de los 17 Objetivos de Desarrollo Sostenible de las Naciones Unidas (ODS). […] |

| Error / labels | Evaluation / work ID | Similarity stratum / score | Title | Abstract text excerpt |
| --- | --- | --- | --- | --- |
| Missed mismatch<br>Gold: 0; predicted: 1 | R0349<br>W7139754038 | similarity_lt_0.35<br>0.257 | A new Prince of Wales? Long live the King! | Book abstract: This anthology investigates sports stardom in its global context across the spectrum of spectator sport […] |
| False mismatch<br>Gold: 1; predicted: 0 | R0374<br>W2315553601 | similarity_0.35_to_lt_0.45<br>0.400 | Sources of American Styles in the Music of the Beatles | Surveying the events leading up to the November 22, 1963, release of the Beatles' second LP in Britain, Philip Norman writes: […] |
| False mismatch<br>Gold: 1; predicted: 0 | R0402<br>W23053464 | similarity_lt_0.35<br>0.202 | The Education Value of Direct Broadcasting Satellites and the Heightened Need for International Agreement | Beyond a critical point within finite space freedom diminishes as numbers increase […] |
| False mismatch<br>Gold: 1; predicted: 0 | R0415<br>W7153013077 | similarity_0.45_to_0.55<br>0.481 | CHANGES IN THE CHEMICAL COMPOSITION OF DESHELLED CURRANT DURING PRODUCTION | В работе исследовалось влияние процесса проращивания на химическийсостав зерен голозерного овса различных сортов. […] |
| False mismatch<br>Gold: 1; predicted: 0 | R0452<br>W7206588415 | similarity_lt_0.35<br>0.188 | Ruth Laird - Student | The Clark County Idaho Historical Photograph Collection consists of 5,000 images that depict people, events and locations from the early history and subsequent development of Clark County, Idaho. […] |
| False mismatch<br>Gold: 1; predicted: 0 | R0453<br>W3001547491 | similarity_lt_0.35<br>0.187 | Human capital and its importance in the economy | специфику конкретного процесса и представить развернутый ответ оценки эффективности его жизнедеятельности. |
| False mismatch<br>Gold: 1; predicted: 0 | R0458<br>W1150829894 | similarity_lt_0.35<br>0.210 | 分析微生物学“公产”的一种框架 | 很明显，植物专利交易被认为是理所当然的。 […] 引自1936年的《纽约客》。（White, 1990） |

**Notes:** Gold denotes the human-reference label; predicted denotes the Qwen label. Label 0 indicates mismatch and label 1 match. A false mismatch is a reference match predicted to be a mismatch; a missed mismatch is a reference mismatch predicted to be a match. Similarity-stratum names and numerical scores are retained as

supplied. The work-ID column gives the OpenAlex identifier from the source record. Titles are reproduced as supplied. Abstract entries are selected verbatim excerpts rather than complete reproductions of the supplied text; […] marks editorial omissions. Source irregularities, including missing spaces and incomplete words, are retained within excerpts; no missing text has been reconstructed. Excerpts illustrate textual features and may not provide enough context to reassess the reference judgment. This table inventories observed annotation-level errors, not weighted population counts. Raw category counts should not be interpreted as population frequencies without accounting for the sampling design. All reference labels are preserved; the inventory does not constitute a reassessment of the individual annotations.

## A.6 Sensitivity of mismatch recall to unobserved errors

No mismatches were observed among the 100 annotated pairs with cosine similarity above 0.55 that Qwen predicted to be matches. This sampling cell contains 17,506 pairs. The sensitivity analysis adds hypothetical mismatches among the unannotated pairs in this cell while holding the estimates for all other cells fixed. Each added mismatch increases the recall denominator for both workflows but leaves their true-positive counts unchanged: the cutoff skips the pair, and all-pairs Qwen predicts a match.

**Table A5.** Sensitivity of human-reference mismatch recall to hidden mismatches in the highest-similarity Qwen-predicted-match cell.

| Additional hidden mismatches | Recall: cutoff $<0.55$ | Recall: all-pairs Qwen |
| --- | --- | --- |
| 0 (reported baseline) | 65.1% | 66.3% |
| 10 | 58.3% | 59.4% |
| 30 | 48.3% | 49.1% |
| 100 | 30.1% | 30.6% |

**Notes:** Using the rounded counts in Table 4, recall is approximated as $56/(86 + k)$ for the cutoff and $57/(86 + k)$ for all-pairs Qwen, where $k$ is the assumed number of additional mismatches. The scenarios are illustrative; they are neither revised estimates nor confidence intervals.

With 30 additional mismatches in this cell, the cutoff would skip about 31 mismatches rather than one, compared with about 29 missed by Qwen among the processed pairs. The cutoff would still retain 56 of the 57 human-confirmed mismatch flags from all-pairs Qwen while routing only 6.7% of pairs to Qwen.